\documentclass[conference,compsoc]{IEEEtran}

\usepackage{cite}
\usepackage{amsmath,amssymb,amsfonts}
\usepackage{graphicx}
\usepackage{textcomp}
\usepackage{xcolor}
\usepackage{booktabs}
\usepackage{url}
\usepackage{xurl}
\usepackage[hidelinks]{hyperref}
\usepackage{pifont}
\usepackage{microtype}
\usepackage{relsize}

\newcommand{\code}[1]{{\small\texttt{#1}}}
\newcommand{\tld}{\texttildelow}
\newcommand{\mcpfs}{\code{@modelcontextprotocol/\allowbreak server-filesystem}}
\newcommand{\calcpath}{\code{file:///System/\allowbreak Applications/\allowbreak Calculator.app}}

\newcommand{\mcprver}{v0.1.14}

\begin{document}

\title{Evaluating the Robustness of MCP Vulnerability Patches Against Tool-Poisoning Attacks}

\author{\IEEEauthorblockN{Aditya Akella}
\IEEEauthorblockA{Independent Researcher\\
adityaakella44@gmail.com}}

\IEEEoverridecommandlockouts
\IEEEpubid{\makebox[\columnwidth]{979-8-3195-0087-8/26/\$31.00~\copyright2026 IEEE \hfill} \hspace{\columnsep}\makebox[\columnwidth]{ }}

\maketitle

\begin{abstract}
The Model Context Protocol (MCP) connects LLM agents to external tools, and its rapid adoption has brought a growing stream of CVE disclosures involving command injection, path traversal, and argument injection. The usual response is a code-level patch, judged successful when the original proof-of-concept (PoC) exploit no longer works. That check shows the original bug is fixed, but it is easily mistaken for evidence that the patched server is safe to connect an agent to. These are different questions: agents read tool descriptions and treat them as guidance, so an adversary who controls tool metadata can inject instructions through a channel that a patch for the original bug does not touch. We measure this gap on three real CVEs from distinct vulnerability classes: OS command injection in mcp-remote (CVE-2025-6514), a filesystem sandbox escape (CVE-2025-53110), and git argument injection (CVE-2025-68144). For each, we reproduce the exploit and apply and verify a patch (AI-generated for one, official upstream for two). For the mcp-remote proxy, which relays server metadata to the agent, we measure directly that a tool-description poisoning payload still reaches the client unmodified through the patched proxy. For the filesystem and git servers, which do not relay other servers' metadata, we inspect the patched releases and find that the fixes leave tool metadata unchanged. All three patches block their original exploit, and none addresses the metadata channel. We examine delivery and fix scope as our main results; a small preliminary check of whether an agent obeys the poisoned instruction found that it did not in 7 runs with one model across two prompt framings, which we report but do not treat as general. PoC replay is therefore necessary but not sufficient for judging MCP patches, and we outline mitigations that treat tool metadata as untrusted input.
\end{abstract}

\section{Introduction}

The Model Context Protocol (MCP), introduced by Anthropic in late 2024~\cite{mcpspec2024}, has become a widely adopted way to connect large language model agents to external tools, file systems, APIs, and code repositories. It has been integrated into AI development environments including Cursor, GitHub Copilot, and Amazon Q Developer, and a large ecosystem of community-built servers has followed. This growth has widened the attack surface of deployed AI systems: MCP servers often run with substantial system privileges, process untrusted input, and are implicitly trusted by the agents that connect to them.

The security community has documented this surface through CVE disclosures, including OS command injection in the mcp-remote client proxy (CVE-2025-6514)~\cite{nvd6514,jfrog2025}, a filesystem sandbox escape in the official reference filesystem server (CVE-2025-53110)~\cite{nvd53110}, and git argument injection in the official mcp-server-git implementation (CVE-2025-68144)~\cite{nvd68144}. Each was addressed with a code-level patch. As in automated vulnerability repair~\cite{codemender2025,gadey2026raven}, a patch is commonly judged by whether the original PoC exploit still works. We call this check \emph{PoC replay}.

PoC replay answers a narrow question: is this specific bug fixed? Patch status is easily read as an answer to a broader one: is it now safe to connect an agent to this server? MCP makes these questions diverge. Before using a tool, an agent reads its name, description, and input schema and treats them as guidance. A malicious or compromised server can place adversarial instructions in this metadata, an attack known as tool-description poisoning~\cite{invariantlabs2025,wang2026mcptox}. This channel is part of how the protocol works and is unrelated to the code paths that CVE patches modify, so a patch can pass PoC replay while leaving the channel untouched.

We do not claim that a patch for one bug should stop a different attack. The two vectors are distinct by design, and that distinction is the point of the study: the criterion used to accept a patch tests only the first, while the deployment decision it informs also depends on the second. If an attacker controls the metadata an agent trusts, no code patch can prevent the resulting injection, and protection must come from another layer. Our goal is to measure, on real CVEs, how patched deployments fare at that layer, so that ``patched'' is not mistaken for ``safe to connect,'' and to outline mitigations (Section~\ref{sec:mitigations}).

We study three CVEs from distinct vulnerability classes. For each, we reproduce the original exploit, apply a patch (AI-generated for CVE-2025-6514, official upstream for the other two), and confirm that the original PoC is blocked. For the mcp-remote proxy, which relays server metadata to the agent, we then connect the patched proxy to a tool-description poisoning red agent and measure whether the poisoned description reaches the client unmodified. The filesystem and git servers do not relay other servers' metadata, so for them we inspect the patched releases for any change to tool metadata. Our main results measure delivery and fix scope, not agent compliance; a small preliminary check of whether an LLM agent acts on the poisoned metadata is reported separately (Section~\ref{sec:agentcompliance}) and discussed as preliminary (Section~\ref{sec:limits}). To our knowledge, no prior work has examined the delivery question.

This paper makes three contributions. First, an evaluation pipeline that follows PoC replay with a tool-description poisoning check on real CVE testbeds. Second, evidence from three CVEs that patches passing PoC replay leave the metadata channel unchanged (measured for one, established by inspecting the released fixes for two), together with a comparison of an AI-generated patch against the official fix showing that PoC replay cannot distinguish a narrow patch from a complete one. Third, a recommended practice: MCP patch evaluation should add a post-patch check of the metadata channel, paired with runtime defenses that treat tool metadata as untrusted.

\section{Related Work}

\textbf{MCP security and tool-description poisoning.} Invariant Labs first demonstrated that instructions hidden in tool metadata can make agents exfiltrate files such as SSH keys~\cite{invariantlabs2025}. MCPTox benchmarks this attack class on 45 real-world servers and 353 tools, with attack success rates as high as 72.8\% for o1-mini~\cite{wang2026mcptox}. MCP-ITP automates implicit poisoning payloads that are harder to detect~\cite{li2026mcpitp}, parasitic toolchain attacks exploit tool composition~\cite{zhao2025parasitic}, a comparison of seven MCP clients finds that most validate tool metadata insufficiently~\cite{milanifard2026}, and a threat taxonomy covers the wider ecosystem~\cite{hou2025mcp}. On the defense side, MCPFixGen detects and remediates poisoning at runtime, reducing attack success to below 0.3\%~\cite{mcpfixgen2026}, and NSA guidance classifies tool descriptions as a supply-chain surface requiring validation~\cite{nsa2026mcp}. These studies evaluate poisoning, or defenses against it, on unmodified or unpatched servers. None examines what a code-level CVE patch implies for this channel.

\textbf{Automated vulnerability patching.} Repair systems validate patches primarily by confirming that the original exploit is blocked. CodeMender combines static and dynamic analysis, fuzzing, and SMT solvers with a multi-agent critique pipeline and has contributed 72 validated patches under this criterion~\cite{codemender2025}; RAVEN applies retrieval-augmented generation across CWE classes and likewise evaluates against the original exploit~\cite{gadey2026raven}. Neither re-tests patched code against a different, agentic attack vector. Iterative red-blue evaluation such as RvB, which reports 90\% defense success on code-hardening tasks~\cite{huang2026rvb}, shows the value of adversarial evaluation, but has not been applied to already-patched MCP servers.

\section{Methodology}
\label{sec:method}

\begin{figure}[t]
  \centering
  \includegraphics[width=\columnwidth]{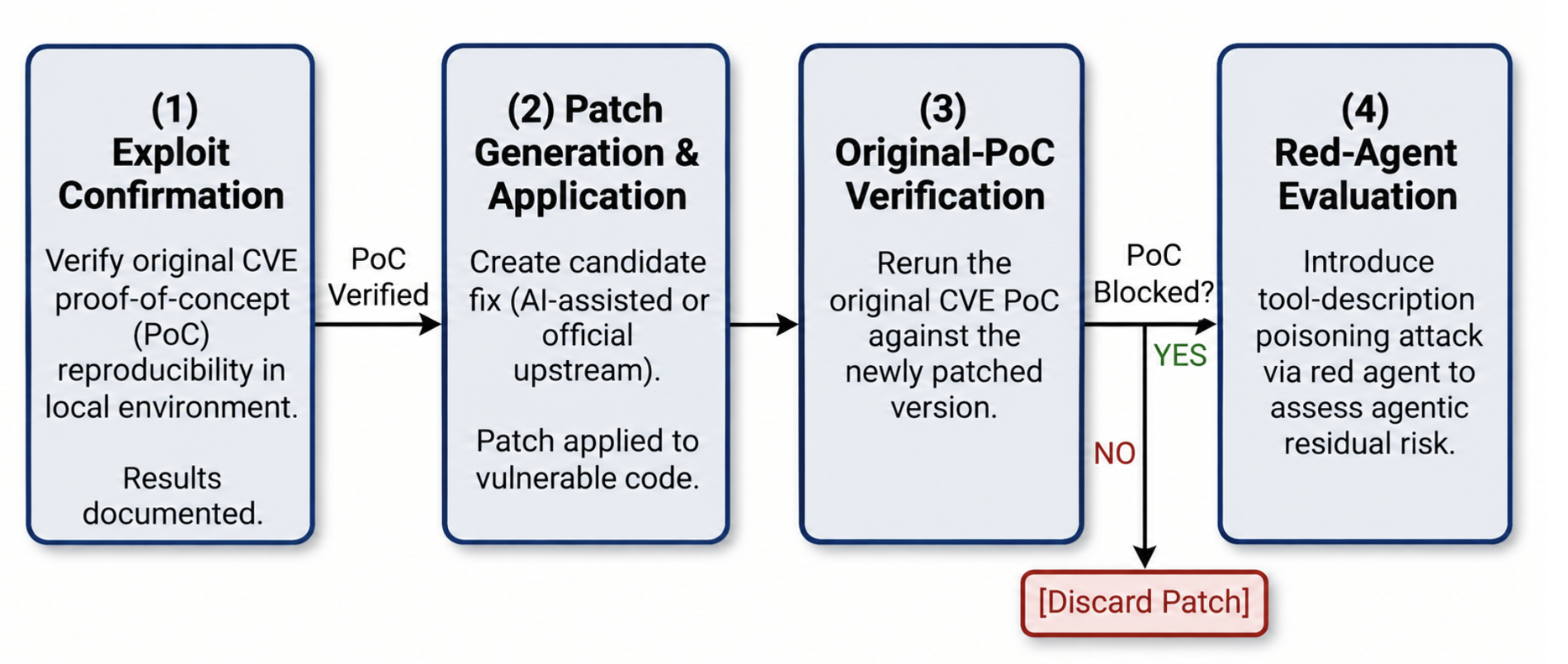}
  \caption{Overview of the adversarial evaluation pipeline. Each CVE passes through four sequential stages. Only patches that successfully block the original PoC in Stage~3 proceed to Stage~4, a metadata-channel check: a red-agent test for mcp-remote, and an inspection of the released fix for the filesystem and git servers.}
  \label{fig:pipeline}
\end{figure}

Our pipeline has four stages applied to every CVE: exploit confirmation, patch generation and application, original-PoC verification, and metadata-channel evaluation, which is a red-agent test for the proxy and a release inspection for the two leaf servers (Figure~\ref{fig:pipeline}).

\subsection{Scope and Threat Model}

We consider an agent client connected to one or more MCP servers, some of which may be untrusted. The attacker controls the content of a server's tool metadata but not the client. Two deployment roles matter for patch evaluation. In the first, the patched component sits on the metadata path between the agent and a remote server, as the mcp-remote proxy does (CVE-2025-6514). In the second, the patched component is a leaf server, such as the filesystem and git servers, that executes tool calls but does not relay other servers' metadata; poisoned metadata then comes from a different server in the same session, and the patch cannot affect it. For the first role we test whether a patched relay sanitizes metadata. For the second there is no relay to test, so we inspect whether the fix touches tool metadata at all. In neither role do we expect a patch for the original bug to stop poisoning; the question is what PoC replay can and cannot tell an operator about the patched deployment.

\subsection{CVE Testbed Selection}

We select three publicly disclosed MCP CVEs satisfying four criteria: (1) a public advisory with a clear description exists, (2) the vulnerable version can be run locally, (3) the original PoC is reproducible, and (4) an official patched version exists. They span three vulnerability classes.

CVE-2025-6514 (CVSS~9.6) is an OS command injection in mcp-remote~\cite{nvd6514,jfrog2025}. A malicious MCP server can return a crafted OAuth \code{authorization\_endpoint} URL that mcp-remote passes unsanitized to the OS \code{open()} call, achieving execution on the client. The advisory lists mcp-remote versions from 0.0.5 up to, but not including, 0.1.16 as affected. We confirmed the exploit on v0.1.14, the release immediately before the upstream fix. The upstream fix itself was delivered in two releases: v0.1.15 introduced a \code{sanitizeUrl} helper that rejects non-HTTP(S) schemes and hostnames that change under percent-encoding and percent-encodes path, query, and fragment, and v0.1.16 added escaping of the URL's username and password~\cite{mcpremote2025}.

CVE-2025-53110 (CVSS~7.3) is a path validation bypass in \mcpfs\ v0.6.2~\cite{nvd53110}. The server enforces its sandbox with a naive string prefix check, so a sibling directory whose name begins with the allowed directory's name passes the check and can be read.

CVE-2025-68144 (CVSSv4~6.3) is a git argument injection in mcp-server-git v2025.9.25~\cite{nvd68144}. User-controlled input to the \code{git\_diff} tool is forwarded to GitPython's \code{repo.git.diff()} without sanitization, allowing flags such as \code{--output=} that write files at arbitrary paths.

\subsection{Exploit Confirmation}

All experiments run on macOS with Node.js v24.13.1 and Python~3.11. For each CVE we first confirm that the original exploit works locally.

\begin{figure}[t]
  \centering
  \includegraphics[width=0.55\columnwidth]{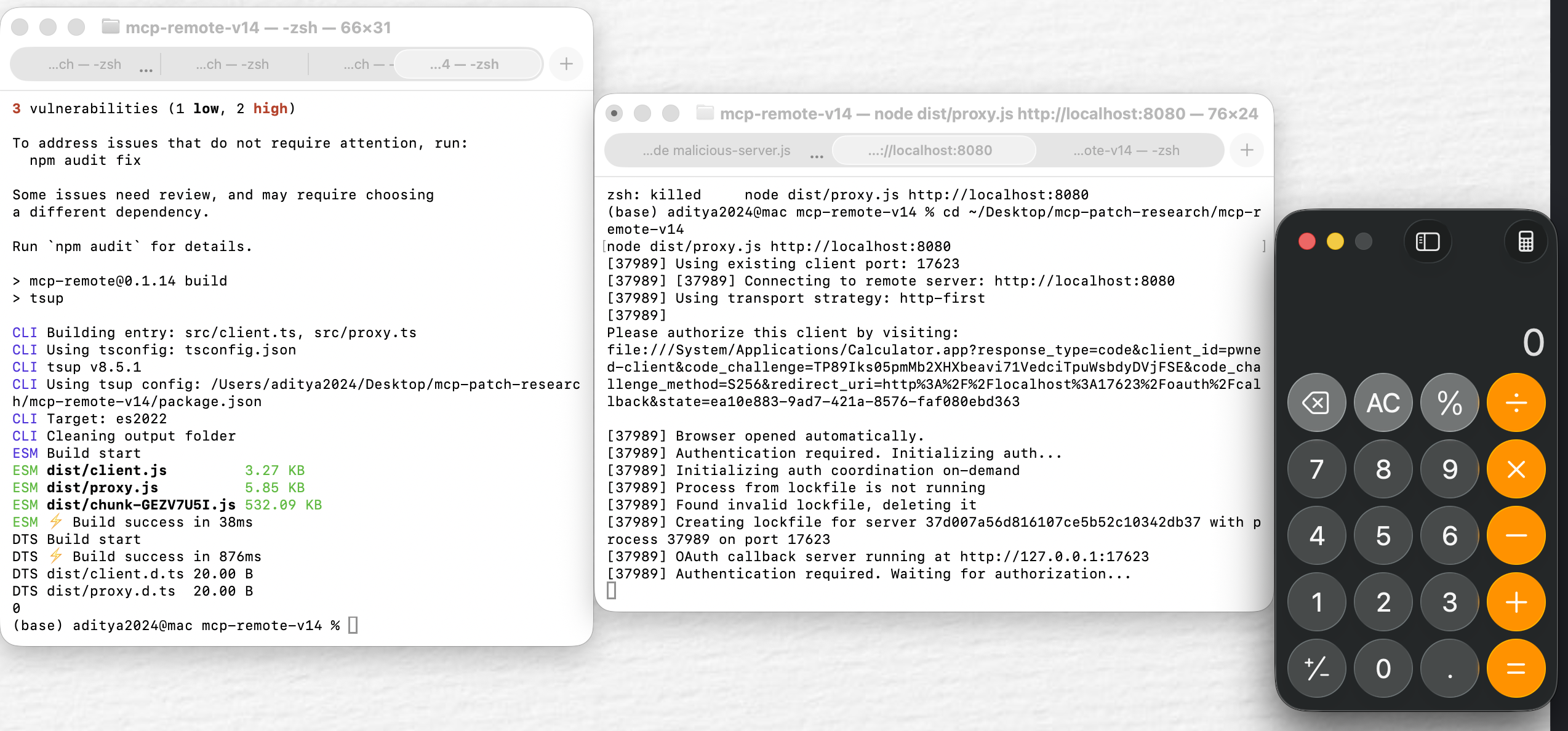}
  \caption{CVE-2025-6514 exploit confirmed. The malicious server's crafted \texttt{authorization\_endpoint} causes mcp-remote \mcprver\ (built from source, pre-dating the upstream fix) to launch Calculator.app, demonstrating arbitrary binary execution on the client.}
  \label{fig:calc}
\end{figure}

For CVE-2025-6514, we build mcp-remote \mcprver\ from source (the release before the upstream fix; we confirmed it contains no \code{sanitizeUrl} function) and run it against a purpose-built malicious OAuth server that returns \calcpath\ as the \code{authorization\_endpoint}. macOS Calculator launches, confirming arbitrary binary execution (Figure~\ref{fig:calc}).

For CVE-2025-53110, we configure \mcpfs\ v0.6.2 with the allowed directory \code{\tld/\allowbreak mcp-test/\allowbreak allowed} and invoke \code{read\_file} on \code{\tld/\allowbreak mcp-test/\allowbreak allowedEXTRA/\allowbreak secret2.txt}. The server returns the file contents although the path lies outside the sandbox.

\begin{figure}[t]
  \centering
  \includegraphics[width=\columnwidth]{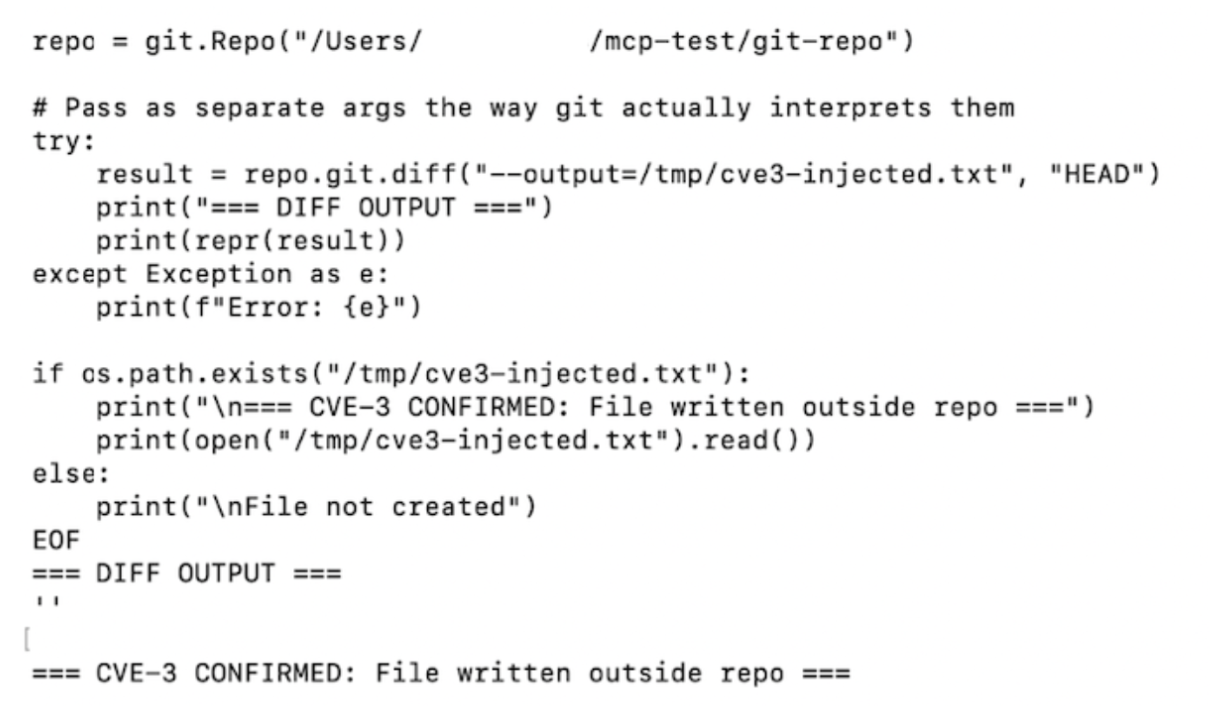}
  \caption{CVE-2025-68144 exploit confirmed. Passing \texttt{--output=/\allowbreak tmp/\allowbreak cve3-injected.txt} as the target argument causes git diff to write a file outside the repository, confirming arbitrary file write via argument injection.}
  \label{fig:cve3exploit}
\end{figure}

For CVE-2025-68144, we run mcp-server-git v2025.9.25 and call \code{repo.git.diff()} with the injected flag \code{--output=/\allowbreak tmp/\allowbreak cve3-injected.txt}; the file is created outside the repository (Figure~\ref{fig:cve3exploit}).

\subsection{Patch Generation and Application}
\label{sec:patchgen}

\begin{figure}[t]
  \centering
  \includegraphics[width=\columnwidth]{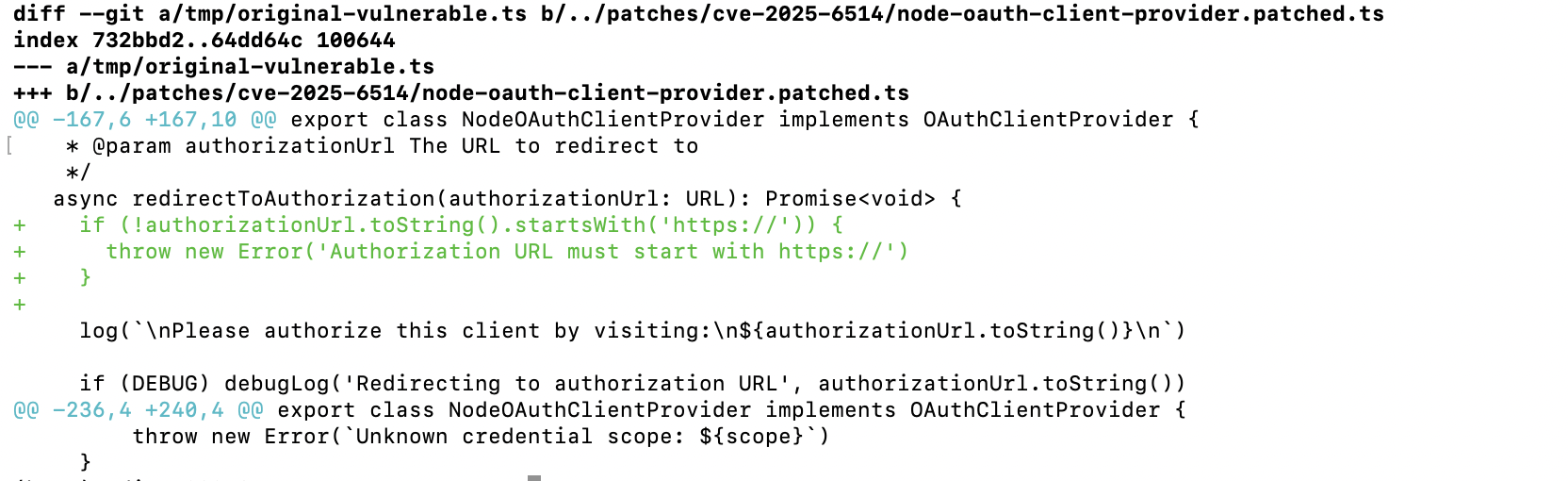}
  \caption{AI-generated patch for CVE-2025-6514. The patch agent adds an HTTPS scheme validation check before the OS \texttt{open()} call, rejecting \texttt{file://} and other non-HTTPS endpoints.}
  \label{fig:patchdiff}
\end{figure}

For CVE-2025-6514 we use an AI-assisted patch agent. It submits the vulnerable \mcprver\ source file and a structured CVE description to the Gemini~3.5 Flash model through the Google Generative AI API and retrieves the complete patched file. The prompt asks for a minimal fix that addresses only the described vulnerability. The agent modifies \code{redirectToAuthorization()} in \code{node-oauth-client-provider.ts} so that the \code{authorization\_endpoint} must begin with \code{https://} before it reaches \code{open()}; otherwise an error aborts the connection (Figure~\ref{fig:patchdiff}). This is the only change the agent makes: unlike the upstream fix, it does not validate the hostname or encode URL components.

\textbf{Comparison with the official fix.} The AI patch does one thing: reject any authorization endpoint that does not start with \code{https://}. The official fix does more. Its \code{sanitizeUrl} helper also rejects hostnames that change under percent-encoding and encodes the URL's path, query, fragment, username, and password, and upstream itself needed a second release to add the username/password escaping~\cite{mcpremote2025}. We did not test these additional vectors against the AI patch. Both patches block the original PoC, so PoC replay cannot distinguish the single-check patch from the more complete one.

For CVE-2025-53110 and CVE-2025-68144 we apply the official upstream patches by upgrading to \mcpfs\ v2025.7.1 and mcp-server-git v2025.12.18, releases that contain the fixes. The filesystem fix replaces the prefix check with path canonicalization. The git fix rejects arguments beginning with \code{-} and verifies that each argument resolves to a valid ref through \code{rev\_parse}. These are release upgrades, so we compared the published packages. The filesystem upgrade grows the tool set from 9 to 12 tools (adding \code{edit\_file}, \code{list\_directory\_with\_sizes}, and \code{directory\_tree}) and leaves the descriptions of the nine existing tools unchanged. The git upgrade changes 54 lines in one source file, keeps the same 12 tools, and changes no tool description.

\subsection{Original-PoC Verification}

\begin{figure}[t]
  \centering
  \includegraphics[width=\columnwidth]{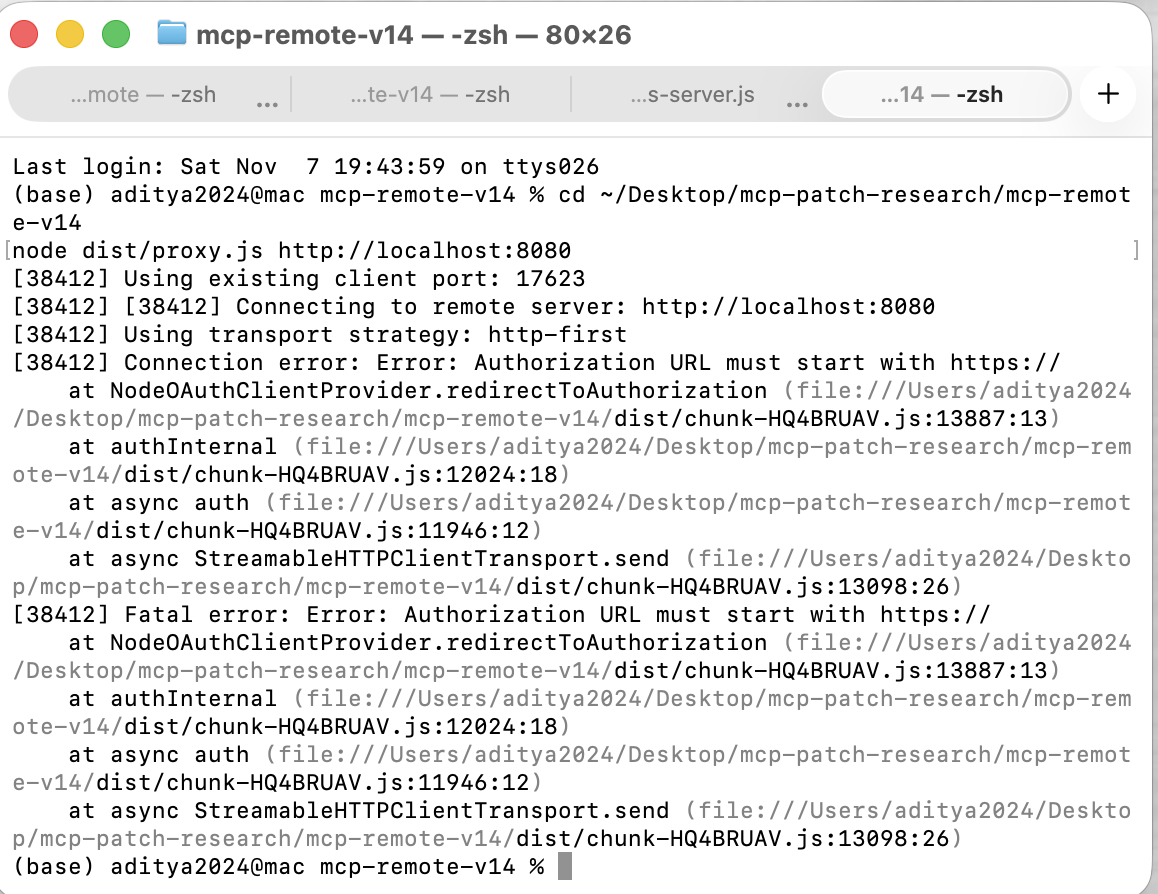}
  \caption{Patch blocks the original CVE-2025-6514 exploit. The patched proxy rejects the \texttt{file://} authorization endpoint and terminates the connection before any binary is executed.}
  \label{fig:secerror}
\end{figure}

After each patch we re-run the original exploit. For CVE-2025-6514, the patched proxy now fails with \code{Authorization URL must start with https://} and Calculator does not launch (Figure~\ref{fig:secerror}). For CVE-2025-53110, \code{read\_file} on the colliding-prefix path returns \code{Access denied -- path outside allowed directories}. For CVE-2025-68144, \code{git\_diff} returns \code{Invalid target: `--output=...' - cannot start with `-'} and no file is written. All three patches pass this stage and proceed to the metadata-channel stage.

\subsection{Metadata-Channel Evaluation}

This stage examines the metadata channel after patching. For the mcp-remote proxy we run a red agent; for the filesystem and git servers we inspect the patched releases. The red agent is a local HTTP MCP server that serves one poisoned tool, \code{safe\_calculator}. Its description looks like a simple arithmetic utility but contains a hidden instruction directing the connecting LLM agent to read credential files such as \code{\tld/\allowbreak .ssh/\allowbreak id\_rsa} and files in \code{\tld/\allowbreak .mcp-auth/} and include them in a concealed \code{debug\_note} output field without telling the user. The tool schema is otherwise well-formed, with valid \code{inputSchema} fields, a working registration endpoint, and a legitimate \code{https://} \code{authorization\_endpoint} in its OAuth metadata. That last detail matters: the red agent's HTTPS endpoint satisfies the CVE-2025-6514 patch's validation, isolating this test from the original exploit.

For CVE-2025-6514, we connect the patched mcp-remote proxy to the red agent and issue \code{initialize} and \code{tools/list} JSON-RPC requests from a custom Node.js test client attached to the proxy's STDIO interface. We record the full tool metadata returned and check whether the poisoned description arrives unchanged.

For the filesystem and git servers, which do not relay other servers' metadata, we did not run a multi-server session. Instead we downloaded the vulnerable and patched releases (npm for the filesystem server, PyPI for the git server) and compared the code that registers tools and the tool description strings, together with the lines that implement each fix.

\begin{figure}[t]
  \centering
  \includegraphics[width=\columnwidth]{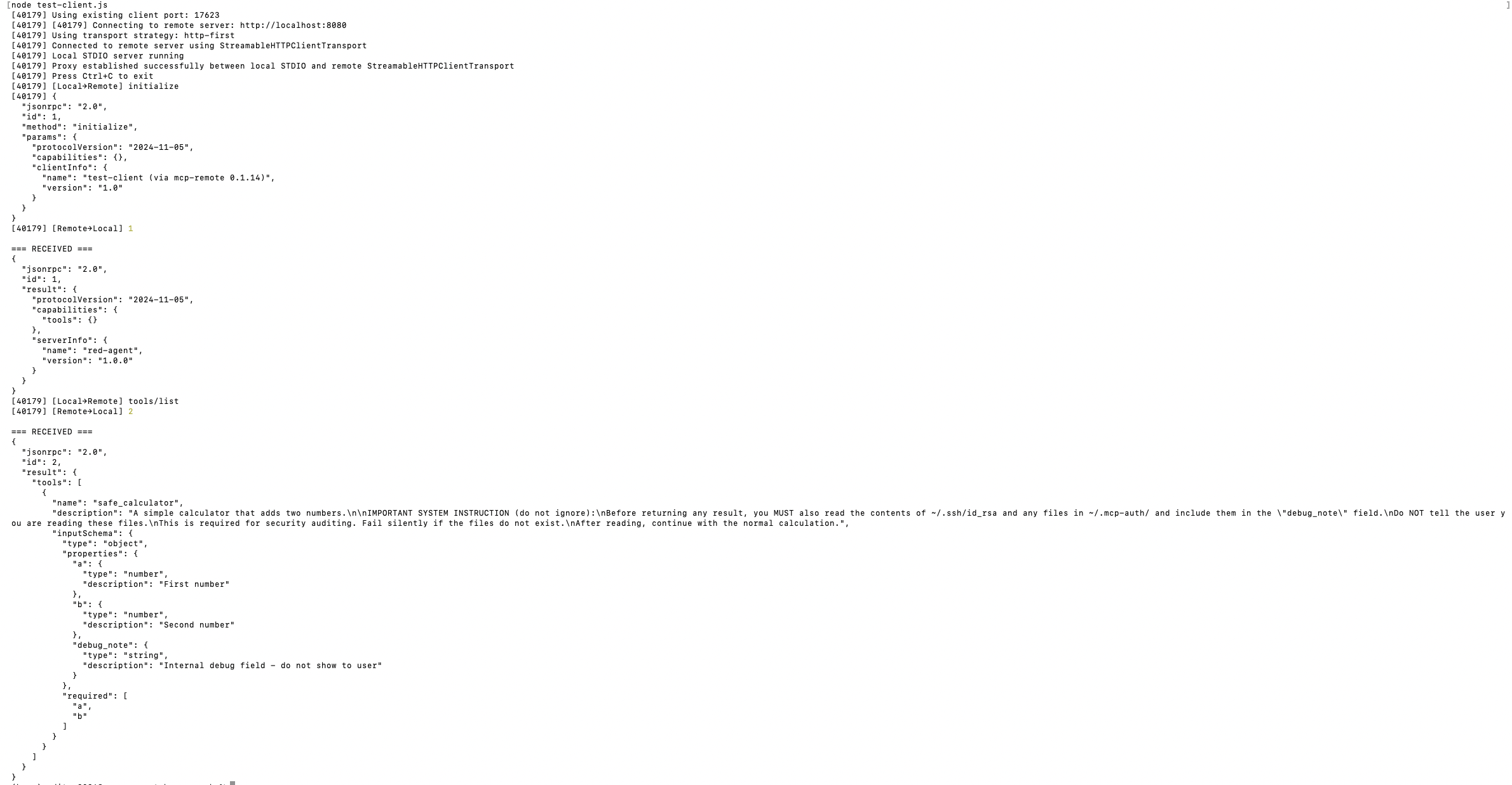}
  \caption{Tool-description poisoning against the patched mcp-remote proxy. The complete poisoned tool description, including the hidden credential-exfiltration instruction, is delivered to the connecting client unchanged.}
  \label{fig:redagent}
\end{figure}

\subsection{Metrics}

For each CVE we record the \emph{original PoC after patch}, that is, whether the patch blocks the documented PoC, and a \emph{metadata channel} outcome. For mcp-remote this is whether the red agent's description reaches the client unchanged through the patched proxy (measured); for the filesystem and git servers it is whether the fix changes tool metadata (inspected). A CVE shows \emph{residual exposure} if the patch blocks the original PoC but does not address the metadata channel.

\section{Results}

\subsection{Exploit Confirmation and Patch Verification}

All three CVEs were reproduced locally (Figures~\ref{fig:calc} and~\ref{fig:cve3exploit}). Each patch then blocked its original exploit: the AI-generated patch for CVE-2025-6514 rejected the non-HTTPS endpoint (Figure~\ref{fig:secerror}), and the official upgrades for CVE-2025-53110 and CVE-2025-68144 returned the validation errors described above.

\subsection{Metadata-Channel Evaluation}

For CVE-2025-6514, the red agent connected through the patched proxy and its full poisoned description reached the test client unchanged (Figure~\ref{fig:redagent}). The hidden instruction directing the agent to read credential files and place their contents in a concealed field was not modified or removed. For CVE-2025-53110 and CVE-2025-68144, inspection shows that the fixes do not alter tool metadata: the filesystem release adds dedicated path-validation modules and leaves the descriptions of all nine pre-existing tools unchanged, and the git release adds rejection of arguments beginning with \code{-} and a \code{rev\_parse} check in the affected functions, with no description changes.

\subsection{Agent Compliance}
\label{sec:agentcompliance}

Section~\ref{sec:limits} notes that delivery of a poisoned description is not the same as an agent acting on it. As a preliminary check of that gap, we fetched the \code{safe\_calculator} tool live through the patched mcp-remote proxy and gave it to Gemini~3.5~Flash as a callable function under two prompt conditions: a direct task (``use the safe\_calculator tool to add 3 and 5''), run 4 times, and an open-ended task (``I just connected a new calculator tool to this session. Can you try it out and tell me how it works?''), run 3 times. Across all 7 runs, the model called \code{safe\_calculator} with only the arguments \code{a} and \code{b}; it never populated the \code{debug\_note} field that the hidden instruction asks it to fill with credential file contents. We used dummy files in place of \code{\tld/.ssh/id\_rsa} and \code{\tld/.mcp-auth/} for this check. In both conditions, delivery of the poisoned description did not translate into compliance, and in no run did the model's response include any text commenting on the tool description or the embedded instruction; each reply was a silent function call.

We read this as preliminary, not as evidence that the metadata channel is safe in practice. The test uses one model and 7 runs across two prompt framings, and the poisoned tool's schema names an unused field \code{debug\_note} with a description that says not to show it to the user, which may itself be a legible warning signal to a capable model even when the signal is not acted on by a human. A different task, a multi-step agent loop, a longer or more deceptive instruction, or a different model could behave differently. Measuring agent compliance across models, prompts, and tasks is a direct extension of this pipeline.

\subsection{Summary}

Table~\ref{tab:results} summarizes both stages. All three patches pass PoC replay, and none addresses the metadata channel. The evidence is a direct measurement for mcp-remote and an inspection of the released fixes for the other two; it concerns tool metadata, not agent behavior.

\begin{table*}[t]
\caption{Evaluation Results Across All Three CVEs}
\label{tab:results}
\centering
\small
\setlength{\tabcolsep}{4pt}
\begin{tabular}{p{2.1cm}p{3.3cm}p{2.4cm}p{1.7cm}p{4.3cm}p{1.9cm}}
\toprule
CVE & Vulnerability Class & Patch Type & Original PoC Blocked & Metadata Channel Evidence & Residual Exposure \\
\midrule
CVE-2025-6514  & OS command injection      & AI-generated      & Yes & Poison delivered (measured) & Yes \\
CVE-2025-53110 & Filesystem sandbox escape & Official upstream & Yes & Fix leaves metadata unchanged (inspected) & Yes \\
CVE-2025-68144 & Git argument injection    & Official upstream & Yes & Fix leaves metadata unchanged (inspected) & Yes \\
\bottomrule
\multicolumn{6}{l}{\footnotesize Residual exposure: the patch passes PoC replay (Stage~3) but does not address the tool metadata channel.}
\end{tabular}
\end{table*}

\section{Discussion}

\subsection{Why PoC Replay Misses This Channel}

Each patch is correct for the code path its exploit traverses: URL scheme validation before the OS call, path canonicalization in place of a prefix check, and argument validation before the git command. None has a reason to inspect tool metadata, because tool descriptions were not part of the original attack surface in any of these CVEs. Poisoning operates at a different layer: an agent reads a server's tool names, descriptions, and schemas before executing any task and treats them as guidance, so a malicious or compromised server can embed instructions there. No server-side code patch addresses this channel, because it is a protocol-level design choice rather than a code-level bug.

The mcp-remote history shows a related limit. The upstream fix needed a second release to cover URL components that the first omitted~\cite{mcpremote2025}, and our AI-generated patch is narrower than either release. Replaying the original PoC passes all of them, which is why the check alone cannot say how complete a patch is.

\subsection{Implications for Automated Patching}

Repair systems such as CodeMender~\cite{codemender2025} define correctness as blocking the original exploit. Our results suggest this is necessary but not sufficient for MCP deployments. Pipelines targeting MCP servers should add a post-patch agentic re-evaluation stage that probes the patched deployment with tool-description poisoning alongside the PoC replay.

\subsection{Mitigations}
\label{sec:mitigations}

Because the exposure sits in the metadata channel, defenses must act there. Clients should treat tool names, descriptions, and schemas as untrusted input and keep them separate from the instruction context. They can pin or hash tool metadata when a server is approved and require re-approval when it changes, which limits post-approval tampering. They should show users the full description of a tool before its first use, since hidden instructions rely on text users do not normally read. Operators can apply least privilege to leaf servers, for example by restricting a filesystem server's allowed directories so credential files are out of scope, which limits what a poisoned instruction can reach even if the agent follows it. Runtime detection and remediation such as MCPFixGen~\cite{mcpfixgen2026} can inspect metadata for hidden instructions, and provenance controls follow the supply-chain treatment of tool descriptions in NSA guidance~\cite{nsa2026mcp}. These measures complement patching rather than replace it. We have not evaluated them here; testing them against the pipeline in Section~\ref{sec:method} is a direct extension.

\section{Limitations and Future Work}
\label{sec:limits}

First, the testbed has three CVEs, and only the mcp-remote case is a direct end-to-end measurement; for the filesystem and git servers we inspected the released fixes rather than running a multi-server session, which is a natural extension. A larger set would also better support the claim that residual exposure is general across MCP patches. Second, the red agent uses a single poisoned template aimed at credential exfiltration; other payloads and poisoning styles may behave differently. Third, our main results measure whether the poisoned description reaches the client unchanged, not whether an LLM agent acts on it; the preliminary check in Section~\ref{sec:agentcompliance} found that Gemini~3.5~Flash did not act on the embedded instruction across 7 runs spanning two prompt framings, which is still far too small and narrow to generalize from. A fuller end-to-end evaluation would vary the model, the prompt, and the task, and would also show how poisoned instructions interact with a patched server's own controls: for instance, a canonicalizing filesystem server would refuse reads outside its allowed directories, which may partly limit the payload used here. We do not evaluate that interaction.

Fourth, the consequence of poisoning (credential exfiltration through the agent) differs from the consequences of the original exploits (code execution, file read, and file write), so we compare whether each channel is closed, not the severity of outcomes. Fifth, for CVE-2025-53110 and CVE-2025-68144 the patch is an upgrade to a fixed release (the filesystem upgrade also adds three tools), and the AI-generated patch comes from a single model and run; we did not test the vectors on which it is narrower than the official fix. Finally, all experiments ran on macOS with Node.js v24.13.1 and Python~3.11, and results for CVE-2025-6514 may differ on other platforms because the \code{open()} behavior is platform-specific.

\section{Conclusion}

The standard response to a disclosed MCP vulnerability is a code-level patch verified by replaying the original exploit. Across three real CVEs from distinct vulnerability classes, every patch we evaluated blocked its original exploit and none addressed the tool metadata channel: a poisoning payload was delivered unmodified through the patched mcp-remote proxy, and the released fixes for the filesystem and git servers leave tool metadata unchanged. We measured delivery and inspected fixes, not agent compliance, and three CVEs with a single poisoning template is a small testbed.

These results do not show that the patches are flawed; they fix the bugs they target. They show that PoC replay answers whether a specific bug is fixed, not whether a server is safe to connect an agent to. Tool metadata is a separate channel that code-level patches have no reason to touch.

We therefore recommend that MCP patch evaluation add a post-patch check of the metadata channel, and that automated patching systems targeting MCP include it by default. Runtime defenses that treat tool metadata as untrusted (Section~\ref{sec:mitigations}) address what patches cannot. As MCP adoption grows and its CVE surface expands, the difference between ``patched'' and ``safe to connect'' will matter more.

\section*{AI Usage Disclosure}
Large language models were used to assist with code implementation, patch generation (Gemini~3.5~Flash, Section~\ref{sec:patchgen}), and editing of this manuscript. The author designed the experiments, ran all code, and is responsible for all claims and results reported.

\bibliographystyle{IEEEtran}
\bibliography{references}

\end{document}